%% file: infocom2027.tex
\documentclass[conference]{IEEEtran}
\IEEEoverridecommandlockouts
\usepackage{cite}
\usepackage{amsmath,amssymb,amsfonts}
\usepackage{algorithmic}
\usepackage{graphicx}
\usepackage{textcomp}
\usepackage{xcolor}
\def\BibTeX{{\rm B\kern-.05em{\sc i\kern-.025em b}\kern-.08em
    T\kern-.1667em\lower.7ex\hbox{E}\kern-.125emX}}
    
\definecolor{mycitecolor}{RGB}{0,0,127} 
\usepackage[colorlinks=true, linkcolor=mycitecolor, urlcolor=mycitecolor, citecolor=mycitecolor]{hyperref}       
\usepackage{url}            
\usepackage{float}
\usepackage{pifont}
\usepackage{tikz}
\usepackage{wrapfig}
\usepackage{amsmath,amssymb,amsfonts,bm}
\usepackage{algorithmic}
\usepackage{graphicx}
\usepackage{textcomp}
\usepackage{siunitx}
\usepackage{soul}
\usepackage{xspace}
\usepackage{booktabs}
\usepackage{subfig}
\usepackage{multirow}
\usepackage{caption}
\usepackage{balance}
\usepackage[inline]{enumitem}
\usepackage[export]{adjustbox}
\usepackage[ruled,vlined]{algorithm2e}
\usepackage{marvosym} 
\newcommand{\figref}[1]{\hyperref[#1]{Fig.\ref*{#1}}}
\newcommand{\tabref}[1]{\hyperref[#1]{Table.\ref*{#1}}}
\newcommand{\secref}[1]{\hyperref[#1]{\S~\ref*{#1}}}
\newcommand{\appendixref}[1]{\hyperref[#1]{Appendix~\ref*{#1}}}
\newcommand{\equref}[1]{\hyperref[#1]{Equation~\ref*{#1}}}

\newcommand{\methodname}{{MoEWeaver}\xspace}
\newcommand{\squishlist}{
\begin{list}{$\bullet$}{
  \setlength{\itemsep}{0pt}
  \setlength{\parsep}{3pt}
  \setlength{\topsep}{3pt}
  \setlength{\partopsep}{0pt}
  \setlength{\leftmargin}{3.5mm}
  \setlength{\labelwidth}{1em}
  \setlength{\labelsep}{0.5em}}}
\newcommand{\squishend}{\end{list}}

\begin{document}

\title{
\methodname: Efficient and Accurate MoE Inference on Resource-Constrained Devices
}

\author{
    \IEEEauthorblockN{
    Xiangwen Zhuge\IEEEauthorrefmark{1}, 
    Helei Liu\IEEEauthorrefmark{1},
    Shen Xu\IEEEauthorrefmark{1}, 
    Yingkun Hu\IEEEauthorrefmark{1}, 
    Zheng Yang\IEEEauthorrefmark{1},
    and Qiang Ma\IEEEauthorrefmark{1}
    }
    \IEEEauthorblockA{\IEEEauthorrefmark{1} School of Software and BNRist, Tsinghua University}
}

\maketitle

\begin{abstract}

Deploying Mixture-of-Experts (MoE) models on resource-constrained devices is challenging due to their massive expert parameter footprint. 
Existing systems either offload experts to CPU memory, significantly reducing throughput due to slow I/O, or compress the model to fit GPU memory, causing substantial accuracy loss.
We find that compressing experts into shared Bases and expert-specific Deltas offers an opportunity to overcome this trade-off: dense shared Bases favor GPU execution, while compact and sparsely activated Deltas are better suited to the CPU. This retains larger Deltas for accuracy without sacrificing throughput.
Motivated by this, \methodname jointly redesigns hardware-aware model representation, execution pipelining, and runtime scheduling to enable high-throughput, high-accuracy inference.
Experiments across different models and hardware platforms show that \methodname improves accuracy by 13.1\%--57.1\% over compression baselines, and achieves up to 2.1$\times$ speedup over offloading baselines.

\end{abstract}


\input{body/introduction.tex}
\input{body/related_work.tex}

\input{body/motivation.tex}
\input{body/method.tex}

\input{body/evaluation.tex}
\input{body/conclusion.tex}

\bibliographystyle{IEEEtran}
\bibliography{IEEEabrv,reference}

\end{document}

%% file: body/introduction.tex
\section{Introduction}

Mixture-of-Experts (MoE) has become a widely adopted architecture for scaling large language model (LLM) capacity, as exemplified by DeepSeek V4-Pro\cite{deepseekv4}, Kimi K3\cite{kimik3}, Mixtral 8x7B\cite{mixtral8x7b}, and Qwen3-30B-A3B\cite{qwen3_30b_a3b}. By routing each token to only a few experts, MoE increases model capacity without proportionally increasing per-token computation.

However, conditional routing provides computation sparsity but not storage sparsity. Although each token activates only a few experts, the system must retain the full expert pool and make any routed expert available at runtime, creating a mismatch between sparse computation and dense storage. For example, Mixtral 8x7B activates two of eight experts per token, using about 13B parameters while retaining roughly 47B parameters in total. This large memory footprint limits MoE deployment on resource-constrained devices.

\begin{figure}[t]
    \centering
\includegraphics[width=0.99\linewidth]{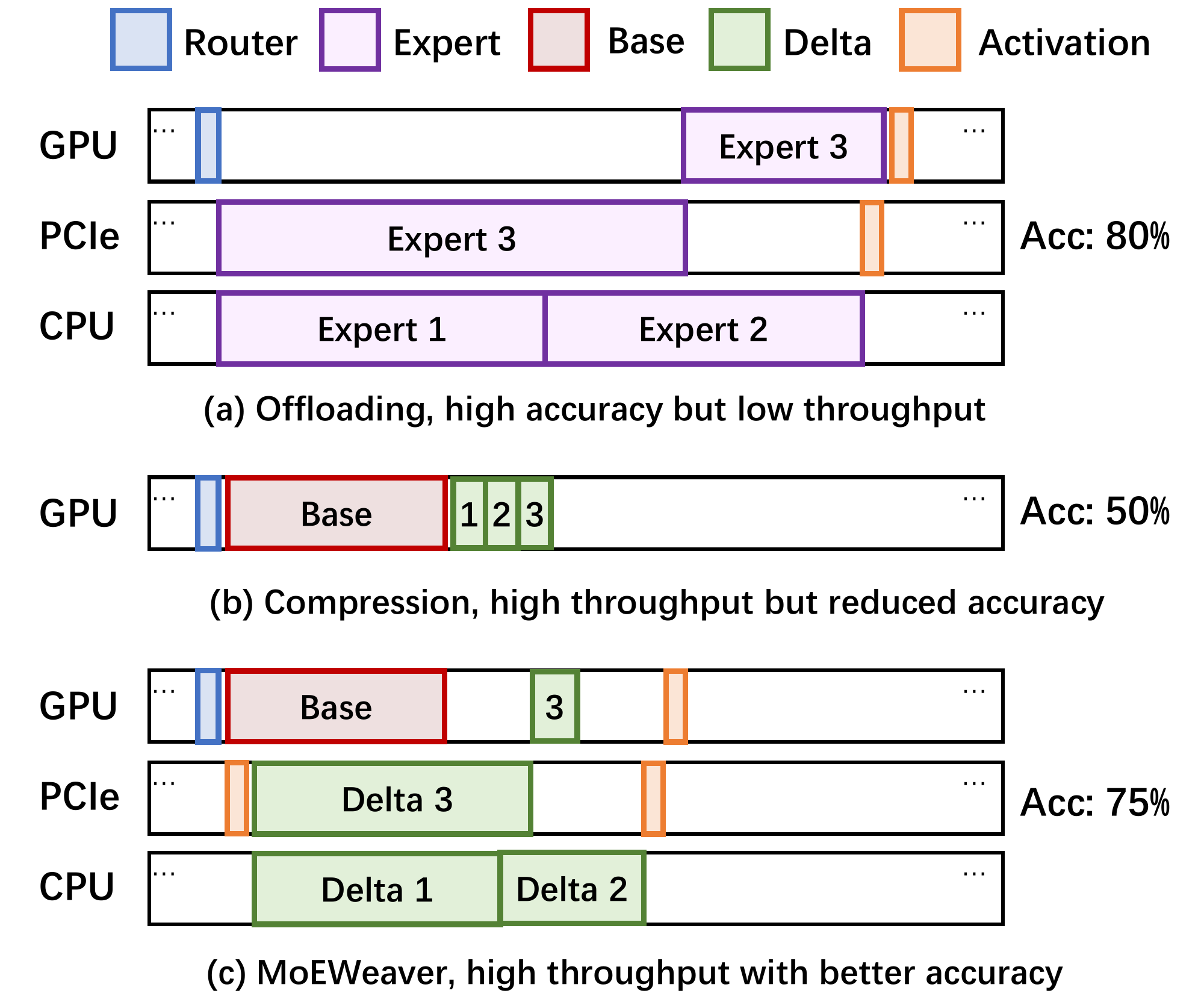}
    \caption{Comparison of MoE expert execution strategies on resource-constrained devices.
(a) Offloading is bottlenecked by CPU computation and PCIe transfer.
(b) Compression suffers accuracy loss under tight memory budgets. 
(c) MoEWeaver places Bases on the GPU and Deltas on the CPU, reducing both compression loss and offloading overhead.}
    \label{fig:intro_comp}
    \vspace{-10pt}
\end{figure}

Existing approaches for deploying large MoE models on resource-constrained devices fall into two categories:

\begin{itemize}[leftmargin=2em, topsep=0pt, parsep=0pt]
    \item The first approach offloads most expert weights to CPU memory to reduce GPU memory usage\cite{moe-infinity,fastinference_offloading,Klotski,fiddler, PowerInfer, FastDecode, HeteGen}, but at the cost of inference throughput, as shown in \figref{fig:intro_comp}(a). When an activated expert is not resident on the GPU, the system must either transfer its weights to the GPU or execute it on the CPU. The former is PCIe-bound, while the latter is CPU-bound.
    \item The second approach compresses expert weights through pruning\cite{NAEE, diep, reap, MoE-I2},  merging\cite{puzzlemoe, retrain-moe, sub-moe}, or sharing bases\cite{mobe, D2-MoE, resmoe} so that the compressed model fits in GPU memory, as shown in \figref{fig:intro_comp}(b). However, under tight GPU memory budgets, fitting a large MoE model typically requires aggressive compression, which can cause significant accuracy degradation.
\end{itemize}

These limitations raise a key question: Can we achieve high inference throughput without substantial accuracy loss?

Recent work on Base--Delta compression suggests a way to bridge this accuracy--throughput trade-off. After neuron permutation alignment, multiple MoE experts can be represented by a shared Base and expert-specific low-rank Deltas,
$
W_i \approx B+\Delta_i,
$
where $B$ captures shared structure and $\Delta_i$ preserves expert-specific information.

Beyond compression, this representation provides a natural partition for CPU--GPU heterogeneous execution. First, sparse MoE routing activates only a small subset of Deltas at each step. Second, Delta weights exhibit concentrated spectral energy and can be represented compactly at low ranks. At practical ranks, Delta projections can be efficiently executed on the CPU (shown in \secref{sec:motivation}).

These properties suggest a natural heterogeneous placement: the shared Base remains on the GPU, while compact and sparsely activated Deltas are stored and executed on the CPU. Accordingly, \methodname preserves more expert-specific information than aggressive compression while avoiding the overhead of full-expert offloading, achieving a better accuracy--throughput trade-off on resource-constrained platforms, as shown in \figref{fig:intro_comp}(c).

However, realizing this design poses three challenges:
\begin{itemize}
    \item Base construction, Delta ranks, and execution paths are tightly coupled by heterogeneous resource constraints. A larger Base reduces Delta computation but consumes more GPU memory, whereas a smaller Base increases Delta size, CPU cost, and compression loss. Compression ratio and accuracy alone cannot capture these hardware trade-offs.
    \item Naive Base--Delta execution incurs high cross-device synchronization overhead. Because SwiGLU applies nonlinear activation within each expert, the Base and Delta outputs of every activated expert must be synchronized and merged before the SiLU activation and element-wise multiplication.
    \item Dynamic workloads require timely pipeline reconfiguration. Per-expert token loads and access frequencies vary across inputs and between the prefill and decoding phases, making fixed Delta execution paths and cache placements quickly suboptimal.
\end{itemize}

In this work, we present \methodname, a CPU--GPU heterogeneous MoE inference framework that enables high-throughput inference while preserving model accuracy. To address the above challenges, \methodname introduces three techniques. (1) \textit{Adaptive Rank Decomposer} jointly determines Base construction, Delta ranks, and execution paths under hardware resource constraints, balancing GPU memory usage, CPU computation, and approximation error. (2) \textit{Stage Fusion Pipeline} reorganizes Base and Delta execution at stage granularity and overlaps CPU computation and data transfer with GPU execution. (3) \textit{Workload Adaptive Scheduler} dynamically adjusts Delta execution paths and GPU cache residency according to routed token loads, expert access frequencies, inference phases, and device states.

The main contributions are as follows:

\begin{itemize}
    \item We propose and implement \methodname, a model--system co-designed MoE inference framework that enables high-accuracy and high-throughput inference under limited GPU memory.
    
    \item We find that Base--Delta decomposition naturally fits heterogeneous hardware: shared Bases favor GPUs, while compact and sparsely activated Deltas favor CPUs. We realize this insight through novel co-designs in model representation, execution pipelining, and dynamic scheduling, providing a new direction for MoE inference on resource-constrained devices.
    
    \item Experiments on Mixtral 8x7B and Qwen3-30B-A3B across diverse hardware platforms show that \methodname improves accuracy by 13.1\%--57.1\% while retaining 90.4\%--94.2\% of the throughput of compression baselines, and achieves up to 2.1$\times$ the throughput of offloading baselines.
\end{itemize}

%% file: body/related_work.tex
\section{Background and Related Work}
\begin{figure}
    \centering
\includegraphics[width=0.99\linewidth]{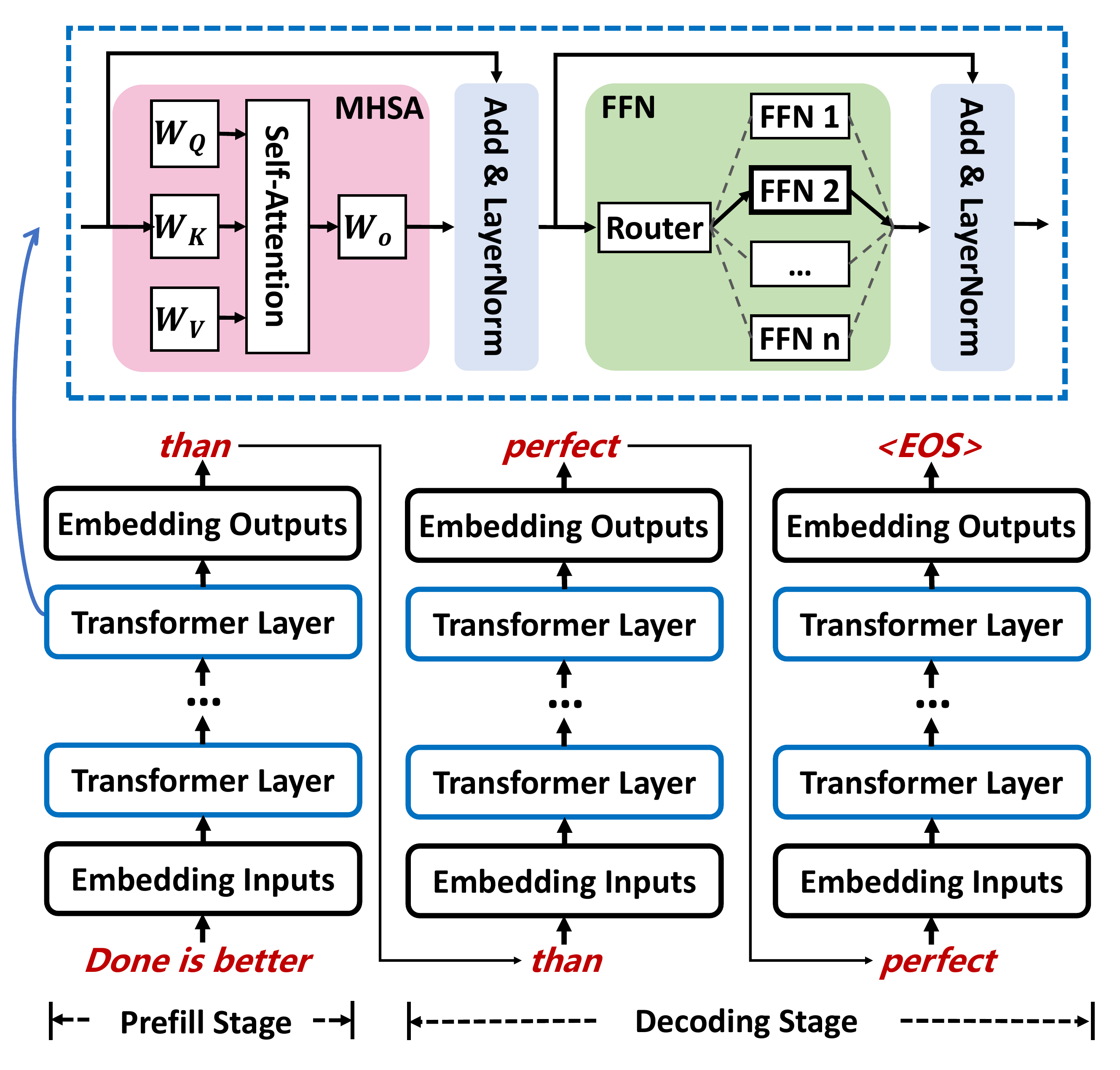}
    \caption{Architecture and inference process of MoE model.}
    \label{fig:inference_process}
    \vspace{-10pt}
\end{figure}

\subsection{MoE Model and Inference}
As illustrated in \figref{fig:inference_process}, MoE models use a router to dynamically activate a sparse subset of parallel experts. While this mechanism achieves computational sparsity by reducing forward-pass overhead, it fails to provide storage sparsity. Because all experts must remain resident in memory to handle dynamic routing, the massive parameter count of MoE models imposes severe memory bottlenecks during inference on resource-constrained devices.

Furthermore, \figref{fig:inference_process} shows that MoE inference comprises prefill and decoding stages with distinct bottlenecks. The prefill stage processes input tokens in parallel via dense matrix multiplications, making it compute-bound. Conversely, the auto-regressive decoding stage has a lower computational load but requires frequent fetching of full weights and the growing KV cache, rendering it memory-bandwidth-bound\cite{Mooncake, distserve, splitwise}. Consequently, separate optimization strategies must be designed for each stage.

\subsection{MoE Offloading}
Model offloading effectively mitigates device memory constraints. For Mixture-of-Experts (MoE) models, this entails retaining massive expert parameters within the larger-capacity CPU memory.

However, this introduces severe performance challenges. When an activated expert experiences a GPU cache miss, the system must choose between two costly paths:

\begin{itemize}
\item Loading the expert onto the GPU\cite{moe-infinity,fastinference_offloading,Klotski}. This is severely constrained by PCIe bandwidth, as the  migration of expert parameters incurs I/O latency. 

\item Computing directly on the CPU\cite{fiddler, PowerInfer, FastDecode, HeteGen}. While this avoids I/O, its computational efficiency is extremely low due to the CPU's weaker parallel matrix processing capabilities.
\end{itemize}

Therefore, cache misses cause severe execution stalls, degrading MoE inference throughput by orders of magnitude.

\subsection{MoE Compression}
MoE model parameters are heavily concentrated in experts. Existing compression methods primarily exploit inter-expert similarities and differences to reduce storage overhead via three strategies: \textbf{Pruning} removes redundant or low-frequency experts and neurons\cite{NAEE, diep, reap, MoE-I2}; \textbf{Merging} aggregates highly similar experts\cite{puzzlemoe, retrain-moe, sub-moe}; \textbf{Base Sharing} extracts global common weights, leaving  expert-specific parameters\cite{mobe, D2-MoE, resmoe}.

However, existing methods typically ignore heterogeneous execution. By focusing entirely on squeezing models into limited GPU memory, they are forced to use aggressively high compression rates on resource-constrained devices, causing severe degradation in model accuracy.

%% file: body/motivation.tex
\section{Motivation}
\label{sec:motivation}
\begin{figure}[t]
    \centering
    \captionsetup[subfloat]{captionskip=2pt} 
    
    \subfloat[Centered Kernel Alignment (CKA) similarity of experts weights.]{%
        \includegraphics[width=0.48\linewidth]{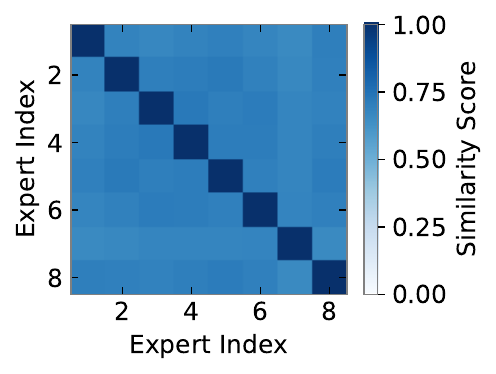}%
        \label{fig:motivation1}%
    }
    \hfill 
    \subfloat[Singular values energy retention of original, base and delta weights.]{%
        \includegraphics[width=0.48\linewidth]{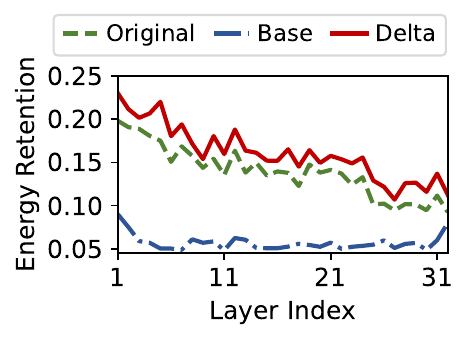}%
        \label{fig:motivation2}%
    }
    \vspace{-5pt}
    \subfloat[CPU Runtime of Low-Rank Gate Projections.]{%
        \includegraphics[width=0.9\linewidth]{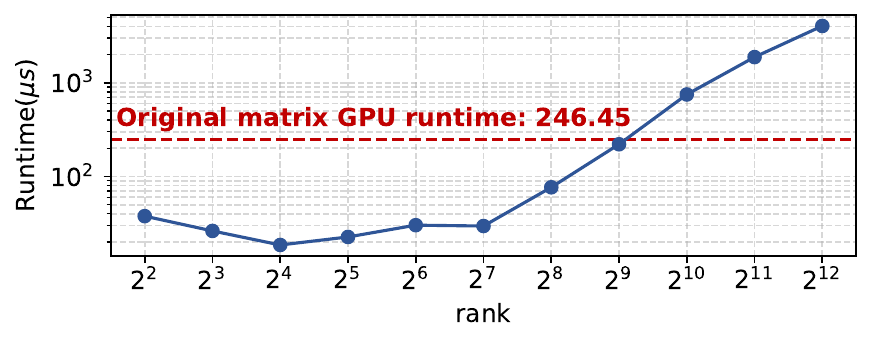}%
        \label{fig:motivation3}%
    }
    
    \caption{Motivating observations on Mixtral 8x7B.}
    \label{fig:motivation_all}
    \vspace{-10pt}
\end{figure}

Recent studies on Base--Delta compression have shown that MoE experts are not fully independent. A group of expert weights can be represented as
\begin{equation*}
    W_i \approx B + \Delta_i,
\end{equation*}
where $B$ is the shared parameter base, and $\Delta_i$ captures expert-specific variation. Preliminary experiments on Mixtral 8x7B explore its suitability for heterogeneous inference.

\textbf{Observation 1: Experts contain substantial shared structure.}
As shown in \figref{fig:motivation1}, the nonzero off-diagonal entries of the Centered Kernel Alignment (CKA)~\cite{CKA} matrix indicate experts share common structures (similarity$>$0.5). This motivates decomposing the aligned experts into a shared Base $B$ and expert-specific Deltas $\Delta_i$.

\textbf{Observation 2: Delta weights are more compressible than Base weights.} \figref{fig:motivation2} compares the singular-value energy retention at rank $r$, defined as $$\operatorname{ER}_r(W) = \frac{\sum_{j=1}^{r}\sigma_j^2}{\sum_{j=1}^{R}\sigma_j^2},$$ where $\sigma_j$ is the $j$-th singular value of a rank-$R$ matrix $W$. A higher $\operatorname{ER}_r$ indicates better low-rank compressibility. 

As shown in \figref{fig:motivation2}, Delta weights consistently achieve higher energy retention than Base weights. This motivates compressing Delta weights into low-rank factors $\Delta_i \approx U_iV_i,$ while retaining a denser representation for the shared Base.

\textbf{Observation 3: Properly compressed Deltas are suitable for CPU execution.}
\figref{fig:motivation3} shows the single-token CPU runtime of low-rank Gate projections across different ranks. For low-to-medium ranks ($r \leq 512$), CPU runtime is comparable to, or even lower than, the GPU runtime of dense projections (Env \#1 in \tabref{tab:hardware_environments}). Furthermore, since sparse MoE routing activates only a subset of experts per token, individual Deltas are executed infrequently. These factors make low-rank Deltas highly suitable for CPU offloading, while shared base or larger-rank Deltas can remain on the GPU.

\textbf{Design implication.}
These observations demonstrate that decomposing experts into a shared Base and low-rank Deltas aligns well with both model structures and hardware characteristics. The dense Base captures shared computation efficiently for GPU execution, while the lightweight, sparsely-activated Deltas offer flexibility for CPU execution. Thus, we formulate each expert as $W_i \approx B + U_iV_i$, serving as the foundation for our heterogeneous execution and runtime scheduling.

%% file: body/method.tex
\section{Method}
\subsection{System Overview}
\begin{figure}[t]
    \centering
    \includegraphics[width=0.94\linewidth]{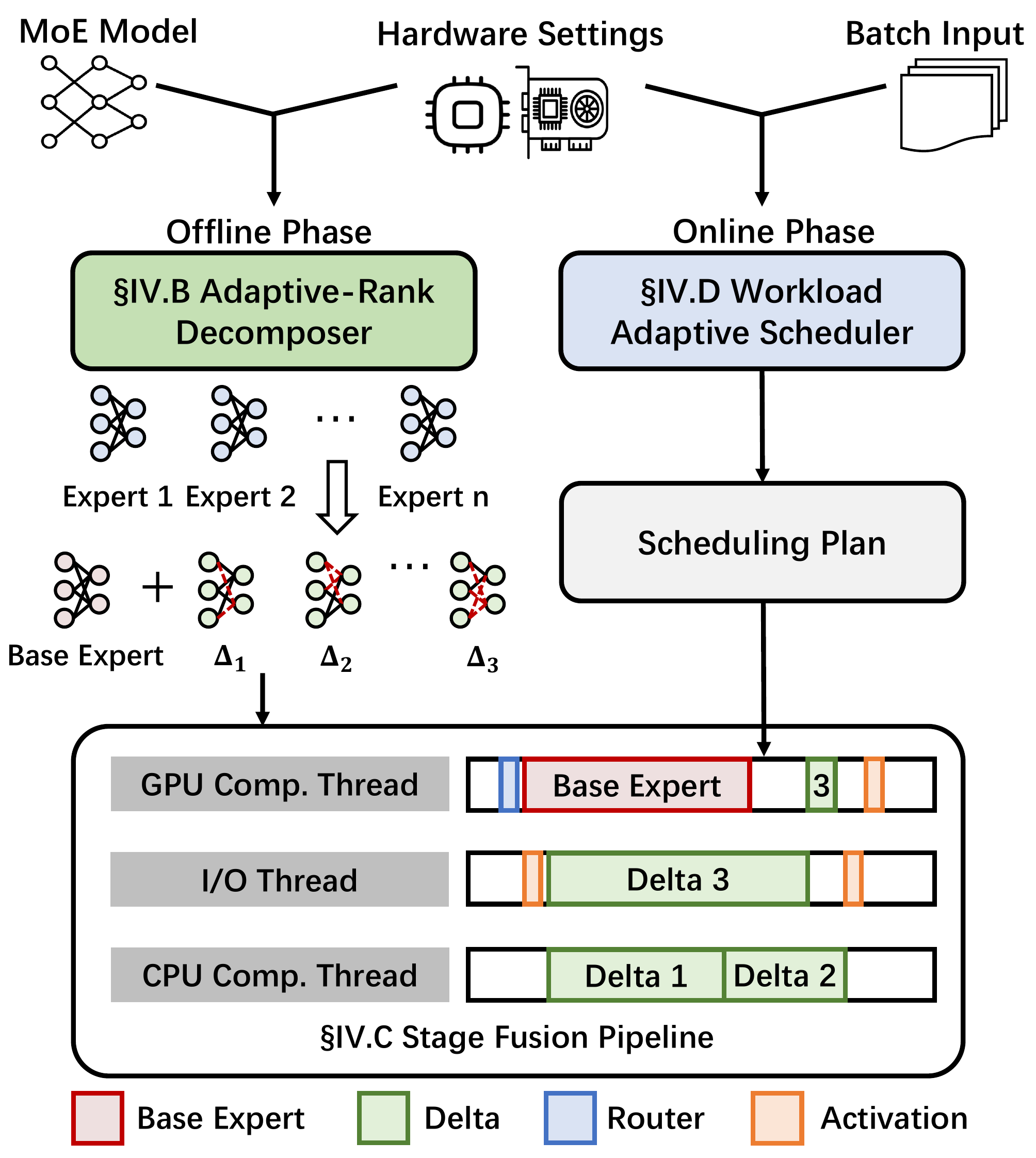}
    \vspace{-5pt}
    \caption{System overview of \methodname.}
    \label{fig:sys_overview}
    \vspace{-10pt}
\end{figure}
\figref{fig:sys_overview} presents the workflow of \methodname. 
Offline, the Adaptive Rank Decomposer splits each MoE expert into a shared Base expert and adaptive-rank Delta components based on model and hardware specs.
At runtime, the Workload Adaptive Scheduler selects the execution path and placement of the activated Deltas for each input batch. 
The resulting plan is executed by the Stage Fusion Pipeline, which overlaps GPU computation, CPU computation, and data transfer.

\subsection{Adaptive Rank Decomposer}
\label{sec:adaptive_rank_base_delta}
\begin{figure*}[t]
    \centering
    \includegraphics[width=\linewidth]{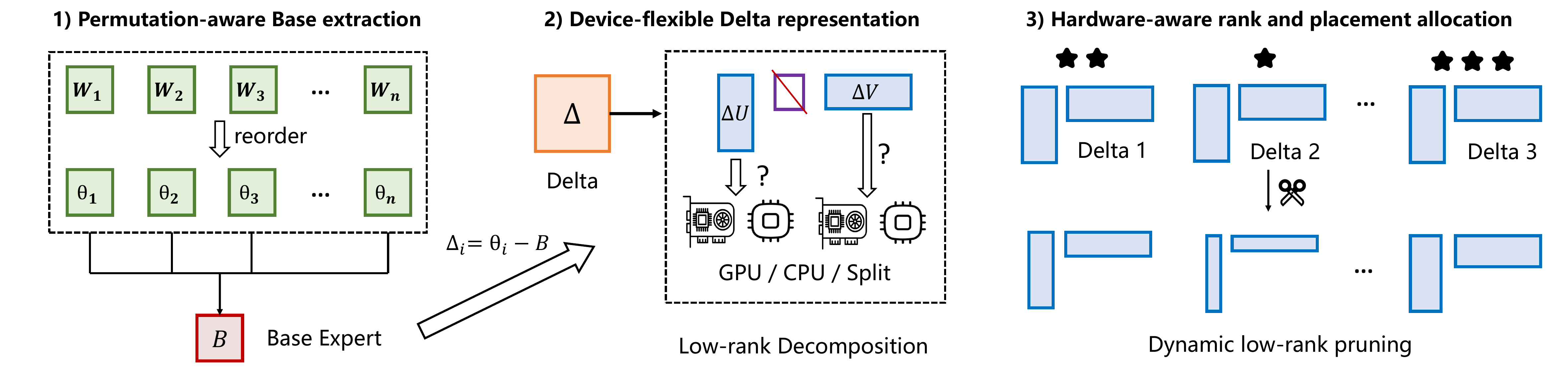}
    \vspace{-15pt}
    \caption{Overall Process of Adaptive Rank Decomposer. (1) It first aligns similar experts and extracts a shared Base from each expert group. (2) The remaining Deltas are represented in a device-flexible low-rank form. (3) Finally, it assigns the rank and initial execution placement of each Delta according to its importance and available resources.}
    \label{fig:decomposer}
    \vspace{-10pt}
\end{figure*}
MoE experts share substantial parameter structure, while their residual differences vary across layers, experts, and projection matrices. A uniform decomposition assigns the same representation capacity to all components and ignores the memory and compute capacities of the target platform. We therefore construct a Base--Delta representation that jointly determines the Base configuration, Delta ranks, and initial execution paths. \figref{fig:decomposer} shows the Adaptive Rank Decomposer.

For expert $i$ in MoE layer $l$, we write
\begin{equation*}
\widetilde{\Theta}_{l,i}
=
B_{l,g(i)}+\Delta_{l,i},
\label{eq:base_delta_decomposition}
\end{equation*}
where $\widetilde{\Theta}_{l,i}$ is the aligned expert, $B_{l,g(i)}$ is the Base shared by group $g(i)$, and $\Delta_{l,i}$ preserves expert-specific parameters.

\subsubsection{Permutation-aware Base extraction}

A gated FFN expert is represented by
$\Theta_{l,i}=(W_{l,i}^{g},W_{l,i}^{u},W_{l,i}^{d})$.
Its intermediate channels admit functionally equivalent permutations; directly aggregating unaligned experts may therefore introduce residuals caused by channel ordering rather than parameter differences.

Let $P_{l,i}$ denote the channel permutation of expert $i$. The aligned expert is
\begin{equation*}
\widetilde{\Theta}_{l,i}
=
\left(
W_{l,i}^{g}P_{l,i}^{T},
W_{l,i}^{u}P_{l,i}^{T},
P_{l,i}W_{l,i}^{d}
\right).
\end{equation*}
For channel $j$ of expert $i$ and channel $k$ of the current Base, we define
\begin{align*}
C_{jk}^{(l,i)}={}&
\alpha
\left\|
W_{l,i}^{u}[:,j]-B_{l}^{u}[:,k]
\right\|_2^2
+
\beta
\left\|
W_{l,i}^{g}[:,j]-B_{l}^{g}[:,k]
\right\|_2^2
\\
&+
\gamma
\left\|
W_{l,i}^{d}[j,:]-B_{l}^{d}[k,:]
\right\|_2^2.
\end{align*}
where $\alpha,\beta,\gamma\geq0$ weight the Up, Gate, and Down projections, respectively. Hungarian matching obtains the minimum-cost permutation $P_{l,i}$.

We measure the normalized expert divergence of layer $l$ as
\begin{equation*}
s_l
=
\frac{
\frac{1}{N_l}
\sum_i
\left\|
\widetilde{\Theta}_{l,i}
-
\bar{\widetilde{\Theta}}_l
\right\|_F
}{
\frac{1}{N_l}
\sum_i
\left\|
\widetilde{\Theta}_{l,i}
\right\|_F+\varepsilon
},
\end{equation*}
where $N_l$ is the number of experts,
$\bar{\widetilde{\Theta}}_l
=
N_l^{-1}\sum_i\widetilde{\Theta}_{l,i}$,
and $\varepsilon>0$ ensures numerical stability. The norm of an expert denotes the joint Frobenius norm of its three projection matrices. A larger $s_l$ produces finer candidate groupings, and \methodname selects the finest grouping whose Base parameters satisfy the GPU memory budget.

For expert group $\mathcal{C}_{l,g}$, the Base is the weighted geometric median
\begin{equation*}
B_{l,g}^{\star}
=
\arg\min_B
\sum_{i\in\mathcal{C}_{l,g}}
w_{l,i}
\left\|
\widetilde{\Theta}_{l,i}-B
\right\|_F,
\end{equation*}
where
$
w_{l,i}
=
\pi_{l,i}/
\sum_{j\in\mathcal{C}_{l,g}}\pi_{l,j}
$
and $\pi_{l,i}$ is the routing frequency measured on calibration data. We alternately update channel permutations and group Bases using Hungarian matching and weighted Weiszfeld iterations.

The resulting Delta is
\begin{equation*}
\Delta_{l,i}
=
\widetilde{\Theta}_{l,i}
-B_{l,g(i)}^{\star}.
\label{eq:delta_construction}
\end{equation*}

\subsubsection{Device-flexible Delta representation}

For projection $m\in\{g,u,d\}$, a Delta matrix of size
$p_{l,m}\times q_{l,m}$ is factorized as
\begin{equation*}
\Delta_{l,i}^{m}
\approx
U_{l,i}^{m}V_{l,i}^{m},
\qquad
\operatorname{rank}
\left(
U_{l,i}^{m}V_{l,i}^{m}
\right)
\leq
r_{l,i}^{m},
\end{equation*}
where
$
U_{l,i}^{m}\in
\mathbb{R}^{p_{l,m}\times r_{l,i}^{m}}
$
and
$
V_{l,i}^{m}\in
\mathbb{R}^{r_{l,i}^{m}\times q_{l,m}}
$.

Let
$
z_{l,i}^{m}\in\{\mathrm{G},\mathrm{C},\mathrm{S}\}
$
denote GPU, CPU, and split execution, respectively. Their profiled costs are
\begin{equation*}
T_{l,i}^{m}(r,z)
=
\begin{cases}
T_{\mathrm{comp}}^{\mathrm{G}}(r),
& z=\mathrm{G},\\[1mm]
T_{\mathrm{comp}}^{\mathrm{C}}(r)
+
T_{\mathrm{comm}}^{\mathrm{C}}(r),
& z=\mathrm{C},\\[1mm]
T_{\mathrm{comp}}^{\mathrm{C},U}(r)
+
T_{\mathrm{comm}}^{\mathrm{S}}(r)
+
T_{\mathrm{comp}}^{\mathrm{G},V}(r),
& z=\mathrm{S}.
\end{cases}
\label{eq:delta_device_cost}
\end{equation*}
The split path computes the rank-space representation with $U$ on the CPU and expands it with $V$ on the GPU.

\subsubsection{Hardware-aware rank and placement allocation}

We estimate the importance of each Delta as
\begin{equation*}
I_{l,i}^{m}
=
\lambda_m
s_l^{\eta}
\pi_{l,i}
\left\|
\Delta_{l,i}^{m}
\right\|_F^2,
\label{eq:delta_priority}
\end{equation*}
where $\lambda_m$ weights the projection type and $\eta$ controls the contribution of layer divergence.

For factorization rank $r$, the two factors occupy
\begin{equation*}
M_{l,i}^{m}(r)
=
M_{l,i}^{m,U}(r)+M_{l,i}^{m,V}(r)
=
b_{\Delta}r
\left(
p_{l,m}+q_{l,m}
\right),
\end{equation*}
where $b_{\Delta}$ is the number of bytes per Delta parameter. The memory assigned to each device is
\begin{align*}
M_{l,i}^{m,\mathrm{G}}(r,z)
={}&
\mathbb{I}[z=\mathrm{G}]M_{l,i}^{m}(r)
+
\mathbb{I}[z=\mathrm{S}]M_{l,i}^{m,V}(r),
\\
M_{l,i}^{m,\mathrm{C}}(r,z)
={}&
\mathbb{I}[z=\mathrm{C}]M_{l,i}^{m}(r)
+
\mathbb{I}[z=\mathrm{S}]M_{l,i}^{m,U}(r).
\end{align*}

\methodname jointly selects rank $r_{l,i}^{m}$ and initial path $z_{l,i}^{m}$ by solving
\begin{equation*}
\max_{\{r,z\}}
\sum_{l,i,m}
I_{l,i}^{m}
\log
\left(
1+r_{l,i}^{m}
\right)
\label{eq:rank_allocation_objective}
\end{equation*}
subject to
\begin{align*}
M_{\mathrm{Base}}
+
M_{\mathrm{runtime}}
+
\sum_{l,i,m}
M_{l,i}^{m,\mathrm{G}}
\left(
r_{l,i}^{m},z_{l,i}^{m}
\right)
&\leq
M_{\mathrm{GPU}},
\\
\sum_{l,i,m}
M_{l,i}^{m,\mathrm{C}}
\left(
r_{l,i}^{m},z_{l,i}^{m}
\right)
&\leq
M_{\mathrm{CPU}},\\
T_{l,i}^{m}
\left(
r_{l,i}^{m},z_{l,i}^{m}
\right)
&\leq
\overline{T}_{l,i}^{m},
\label{eq:latency_budget}
\end{align*}
where $M_{\mathrm{runtime}}$ is the GPU memory reserved for runtime states and temporary buffers, and $\overline{T}_{l,i}^{m}$ is the profiled execution budget. For CPU and split execution, this budget represents the interval that can overlap with GPU Base computation; for GPU execution, it limits additional GPU workload.

Starting from a minimum rank, \methodname greedily allocates a rank increment $\delta r$ according to
\begin{equation*}
S_{l,i}^{m}(r,\delta r,z)
=
\frac{
I_{l,i}^{m}
\left[
\log(1+r+\delta r)-\log(1+r)
\right]
}{
\Delta M_{l,i}^{m}(r,\delta r)
+
\mu
\Delta T_{l,i}^{m}(r,\delta r,z)
},
\end{equation*}
where
\begin{align*}
\Delta M_{l,i}^{m}(r,\delta r)
&=
M_{l,i}^{m}(r+\delta r)-M_{l,i}^{m}(r),\\
\Delta T_{l,i}^{m}(r,\delta r,z)
&=
T_{l,i}^{m}(r+\delta r,z)-T_{l,i}^{m}(r,z),
\end{align*}
and $\mu$ converts execution time into an equivalent allocation cost. For each rank increment, \methodname evaluates all  execution
paths using $S_{l,i}^{m}(r,\delta r,z)$ and applies the highest score candidate until a hardware budget is reached.

The decomposition outputs
\begin{equation*}
\mathcal{M}
=
\left\{
B_{l,g},
P_{l,i},
U_{l,i}^{m},
V_{l,i}^{m},
r_{l,i}^{m},
z_{l,i}^{m}
\right\}.
\end{equation*}
The ranks remain fixed after offline decomposition. At runtime, the scheduler may move a Delta among GPU, CPU, and split paths without changing its factors or reconstructed expert.

\subsection{Stage Fusion Pipeline}
\label{sec:base_delta_pipeline}

\begin{figure}[t]
    \centering
    \includegraphics[width=0.99\linewidth]{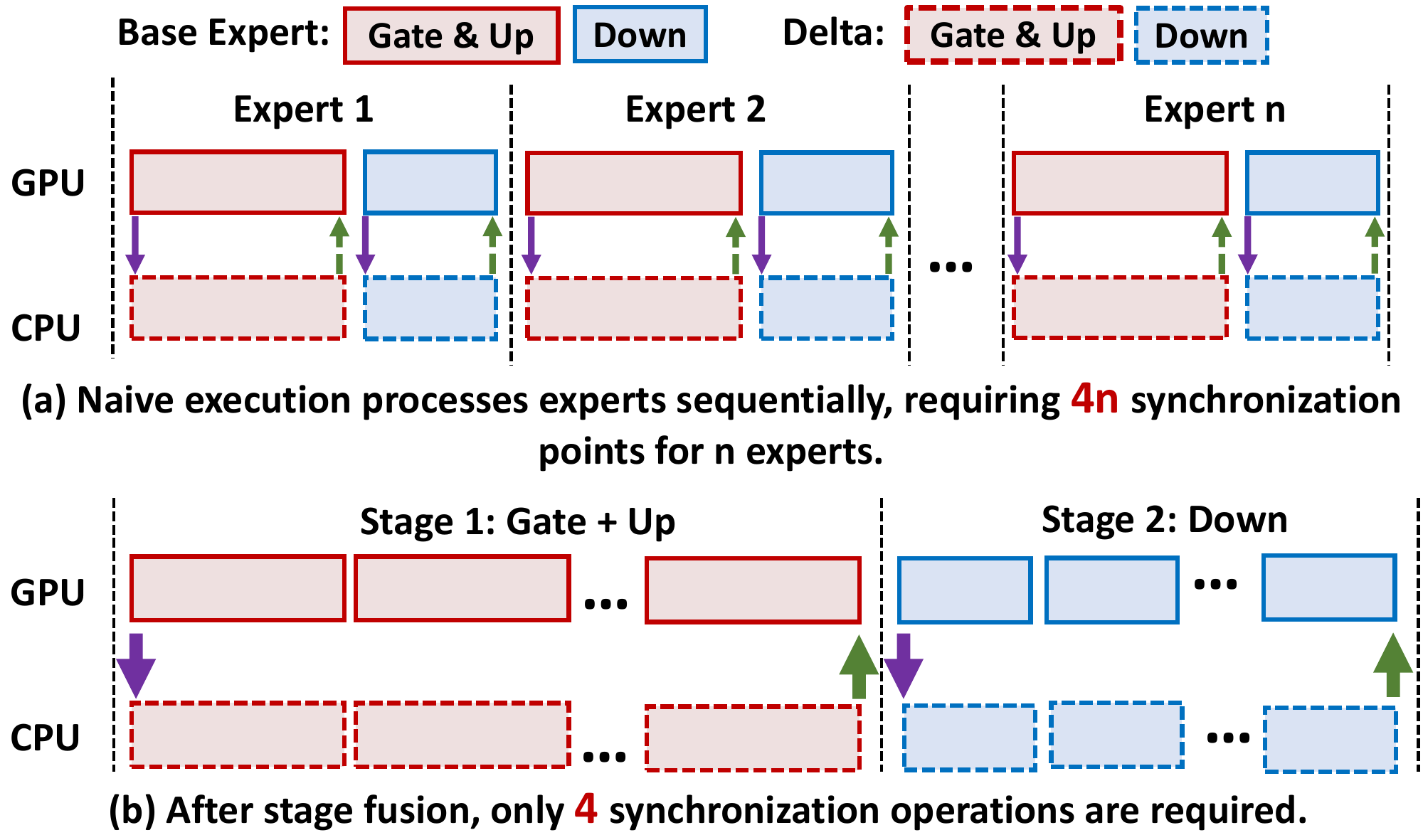}
    \vspace{-15pt}
    \caption{Schematic of cross-expert stage fusion.}
    \label{fig:stagefuse}
    \vspace{-10pt}
\end{figure}

The Base--Delta representation enables an expert projection to follow heterogeneous execution paths. The GPU computes the shared Bases and GPU-resident Deltas, while the CPU processes CPU-resident or split Deltas. A matrix-granular implementation, however, separately transfers activations and synchronizes the gate, up, and down projections of each activated expert, exposing CPU execution on the critical path.

\methodname reorganizes MoE execution at the projection-stage granularity and exchanges low-dimensional rank-space representations between the CPU and GPU.

\subsubsection{Cross-expert stage fusion}

Let $\mathcal{A}_l$ denote the activated experts in layer $l$, and let $X_{l,e}$ contain the tokens routed to expert $e$. Its gated FFN is evaluated as
\begin{align*}
G_{l,e}
&=
X_{l,e}B_{l,g(e)}^{g}
+
X_{l,e}\Delta_{l,e}^{g}, \\
U_{l,e}
&=
X_{l,e}B_{l,g(e)}^{u}
+
X_{l,e}\Delta_{l,e}^{u}, \\
H_{l,e}
&=
\operatorname{SiLU}(G_{l,e})\odot U_{l,e}, \\
Y_{l,e}
&=
H_{l,e}B_{l,g(e)}^{d}
+
H_{l,e}\Delta_{l,e}^{d}.
\end{align*}

The gate and up projections are independent and share the same input. Naively processing the activated experts separately requires $4|\mathcal{A}_l|$ cross-device transfers.

\methodname combines the two projections into a single
\emph{gate+up stage}. After routing, the activations of all activated experts are packed as
\begin{equation*}
X_l^{\mathrm{pack}}
=
\operatorname{Pack}
\left(
\{X_{l,e}\mid e\in\mathcal{A}_l\}
\right).
\end{equation*}
The GPU processes all Base projections and GPU-resident Deltas, while the CPU processes the remaining Deltas. The packed activations are transferred once, and all CPU results are returned in one stage-level transfer. The GPU then merges the Base and Delta outputs and applies the gated activation.

After the gated activation, the resulting intermediate activations are repacked and processed by the down projections as a second stage. The outputs are then weighted by the router and scattered back to the original token order.

As shown in \figref{fig:stagefuse}, it reduces cross-device transfers from
$4|\mathcal{A}_l|$ to $4$ per MoE layer.

\subsubsection{Rank-space heterogeneous execution}

For projection $m\in\{g,u,d\}$, define its input as
\begin{equation*}
Q_{l,e}^{m}
=
\begin{cases}
X_{l,e}, & m\in\{g,u\},\\
H_{l,e}, & m=d.
\end{cases}
\label{eq:projection_input}
\end{equation*}
The offline decomposition produces
\begin{equation*}
\Delta_{l,e}^{m}
\approx
U_{l,e}^{m}V_{l,e}^{m},
~
U_{l,e}^{m}
\in
\mathbb{R}^{p_{l,m}\times r_{l,e}^{m}},
~
V_{l,e}^{m}
\in
\mathbb{R}^{r_{l,e}^{m}\times q_{l,m}},
\label{eq:delta_factorization}
\end{equation*}
where
$r_{l,e}^{m}\ll\min(p_{l,m},q_{l,m})$.

Let
$\mathcal{P}_{l,e}^{m}\in
\{\textsc{GPU},\textsc{CPU},\textsc{Split}\}$
denote the runtime path, initialized by the offline placement
$z_{l,e}^{m}$. The three paths compute
\begin{equation*}
\Delta O_{l,e}^{m}
=
\begin{cases}
(Q_{l,e}^{m}U_{l,e}^{m})V_{l,e}^{m},
&
\mathcal{P}_{l,e}^{m}=\textsc{GPU},\\[1mm]
\operatorname{Recv}_{G}
\!\left(
(Q_{l,e}^{m}U_{l,e}^{m})V_{l,e}^{m}
\right),
&
\mathcal{P}_{l,e}^{m}=\textsc{CPU},\\[1mm]
\operatorname{Recv}_{G}
\!\left(
Q_{l,e}^{m}U_{l,e}^{m}
\right)V_{l,e}^{m},
&
\mathcal{P}_{l,e}^{m}=\textsc{Split}.
\end{cases}
\label{eq:delta_execution_paths}
\end{equation*}

The GPU path places both factors on the GPU, whereas the CPU path evaluates both factors on the CPU and returns the full Delta output. In the split path, $U_{l,e}^{m}$ remains on the CPU and $V_{l,e}^{m}$ is cached on the GPU. The CPU computes
\begin{equation*}
Z_{l,e}^{m}
=
Q_{l,e}^{m}U_{l,e}^{m},
\qquad
\Delta O_{l,e}^{m}
=
Z_{l,e}^{m}V_{l,e}^{m},
\label{eq:rank_space_execution}
\end{equation*}
and transfers only the rank-space code $Z_{l,e}^{m}$. For
$n_{l,e}$ routed tokens, the CPU-to-GPU return volume decreases from
$n_{l,e}q_{l,m}$ to $n_{l,e}r_{l,e}^{m}$ elements:
\begin{equation*}
\frac{
C_{\mathrm{split}}^{C\rightarrow G}
}{
C_{\mathrm{cpu}}^{C\rightarrow G}
}
=
\frac{
r_{l,e}^{m}
}{
q_{l,m}
}.
\label{eq:rank_space_communication}
\end{equation*}

Rank-space execution is integrated with stage fusion. In each stage, the CPU packs the full outputs or rank-space codes of all activated experts into one buffer. The GPU reconstructs split Deltas and merges them with the Base outputs. All paths preserve the same low-rank approximation and differ only in factor placement and execution cost.

\subsubsection{Asynchronous stage execution}

For stage $w\in\{\emph{gate+up},\emph{down}\}$, let
$T_w^{G}$ denote GPU Base and GPU-path Delta computation,
$T_w^{C}$ CPU computation,
$T_w^{\mathrm{in}}$ stage-input transfer, and
$T_w^{\mathrm{ret}}$ the return of full outputs or rank-space codes. The exposed stage latency is approximated by
\begin{equation*}
T_w
=
\max
\left(
T_w^{G},
T_w^{\mathrm{in}}
+
T_w^{C}
+
T_w^{\mathrm{ret}}
\right)
+
T_w^{\mathrm{post}},
\label{eq:stage_latency}
\end{equation*}
where $T_w^{\mathrm{post}}$ includes GPU-side expansion of split Deltas and output merging.

\methodname uses persistent CPU workers, pinned buffers, separate communication and computation streams, and event-based synchronization. The GPU waits only before consuming the CPU results of the current stage, without device-wide synchronization. Stage fusion reduces synchronization and task fragmentation, while rank-space execution reduces CPU-to-GPU communication, allowing more Delta computation to overlap with GPU Base execution.

\subsection{Workload Adaptive Scheduler}
\label{sec:delta_scheduling}

The Base, Delta factors, and ranks are fixed offline. At runtime, \methodname adjusts each Delta's execution path and GPU residency according to expert activation, token distribution, and device state.

\subsubsection{Stage level cost model}

Let $\mathcal{J}_w$ be the Delta tasks in stage $w$, and let
$\rho_j\in\{\textsc{GPU},\textsc{CPU},\textsc{Split}\}$ denote the path of task $j$. The predicted GPU and host costs are
\begin{align*}
\widehat{T}_{w}^{G}(\boldsymbol{\rho})
&=
T_{w,\mathrm{Base}}^{G}
+
\sum_{\rho_j=\textsc{GPU}}T_j^{G},
\\
\widehat{T}_{w}^{H}(\boldsymbol{\rho})
&=
T_{w,\mathrm{in}}
+
\sum_{\rho_j=\textsc{CPU}}T_j^{C}
+
\sum_{\rho_j=\textsc{Split}}T_{j,\mathrm{rank}}^{C}
+
T_{w,\mathrm{ret}}.
\end{align*}
Since the two branches execute concurrently,
\begin{equation*}
\widehat{T}_{w}(\boldsymbol{\rho})
=
\max
\left\{
\widehat{T}_{w}^{G}(\boldsymbol{\rho}),
\widehat{T}_{w}^{H}(\boldsymbol{\rho})
\right\}
+
T_{w,\mathrm{post}}(\boldsymbol{\rho}),
\label{eq:stage_latency_model}
\end{equation*}
where $T_{w,\mathrm{post}}$ includes split-Delta expansion and output merging. The model is initialized offline and updated at runtime.

\subsubsection{Adaptive path assignment}

Each Delta has a cache state
$c_j\in\{\textsc{None},\textsc{Split},\textsc{Full}\}$, with feasible paths
\begin{equation*}
\mathcal{P}(c_j)
=
\begin{cases}
\{\textsc{CPU}\}, & c_j=\textsc{None},\\
\{\textsc{CPU},\textsc{Split}\}, & c_j=\textsc{Split},\\
\{\textsc{CPU},\textsc{Split},\textsc{GPU}\}, & c_j=\textsc{Full}.
\end{cases}
\label{eq:cache_feasible_paths}
\end{equation*}
For each stage, \methodname approximately solves
\begin{equation*}
\min_{\boldsymbol{\rho}}
\widehat{T}_{w}(\boldsymbol{\rho}),
\qquad
\rho_j\in\mathcal{P}(c_j),
\label{eq:path_assignment}
\end{equation*}
by ranking feasible transitions according to
\begin{equation*}
Q_j(\rho\rightarrow\rho')
=
\widehat{T}_{w}(\boldsymbol{\rho})
-
\widehat{T}_{w}
\left(
\boldsymbol{\rho}_{j\rightarrow\rho'}
\right).
\label{eq:path_transition_score}
\end{equation*}
Positive transitions are applied until no further latency reduction is predicted.

\subsubsection{Delta factor caching}

The GPU memory occupied by task $j$ is
\begin{equation*}
M_j(c_j)
=
\begin{cases}
0, & c_j=\textsc{None},\\
M_j^{V}, & c_j=\textsc{Split},\\
M_j^{U}+M_j^{V}, & c_j=\textsc{Full},
\end{cases}
\end{equation*}
subject to
\begin{equation*}
M_{\mathrm{Base}}
+
M_{\mathrm{runtime}}
+
\sum_jM_j(c_j)
\leq
M_{\mathrm{GPU}}.
\label{eq:runtime_gpu_budget}
\end{equation*}
Let
$
\widehat{L}_j(c)
=
\min_{\rho\in\mathcal{P}(c)}
\widehat{L}_j(\rho)
$
be the minimum per-activation cost under state $c$. Cache promotions are prioritized by
\begin{equation*}
D_j(c\rightarrow c')
=
\frac{
h_j
\left[
\widehat{L}_j(c)-\widehat{L}_j(c')
\right]
}{
M_j(c')-M_j(c)
},
\label{eq:cache_benefit}
\end{equation*}
where $h_j$ is the recent activation frequency. Promotion follows
$\textsc{None}\rightarrow\textsc{Split}\rightarrow\textsc{Full}$,
while entries with lower $D_j$ are evicted first.

\subsubsection{Stable reconfiguration}

Path assignment is updated per stage, whereas cache placement changes less frequently. A promotion is accepted only if
\begin{equation*}
Hh_j
\left[
\widehat{L}_j(c)-\widehat{L}_j(c')
\right]
>
T_j^{\mathrm{move}}+\delta,
\label{eq:migration_condition}
\end{equation*}
where $H$ is the scheduling horizon and $\delta$ is a hysteresis margin. Per-task path costs are updated by
\begin{equation*}
\widehat{L}_{j,\rho}^{\,t+1}
=
(1-\alpha)\widehat{L}_{j,\rho}^{\,t}
+
\alpha L_{j,\rho}^{\mathrm{obs},t}.
\end{equation*}
Separate profiles are maintained for prefill and decode. The scheduler modifies only Delta placement and execution paths.

\begin{figure*}[t]
    \centering
    \includegraphics[width=\linewidth]{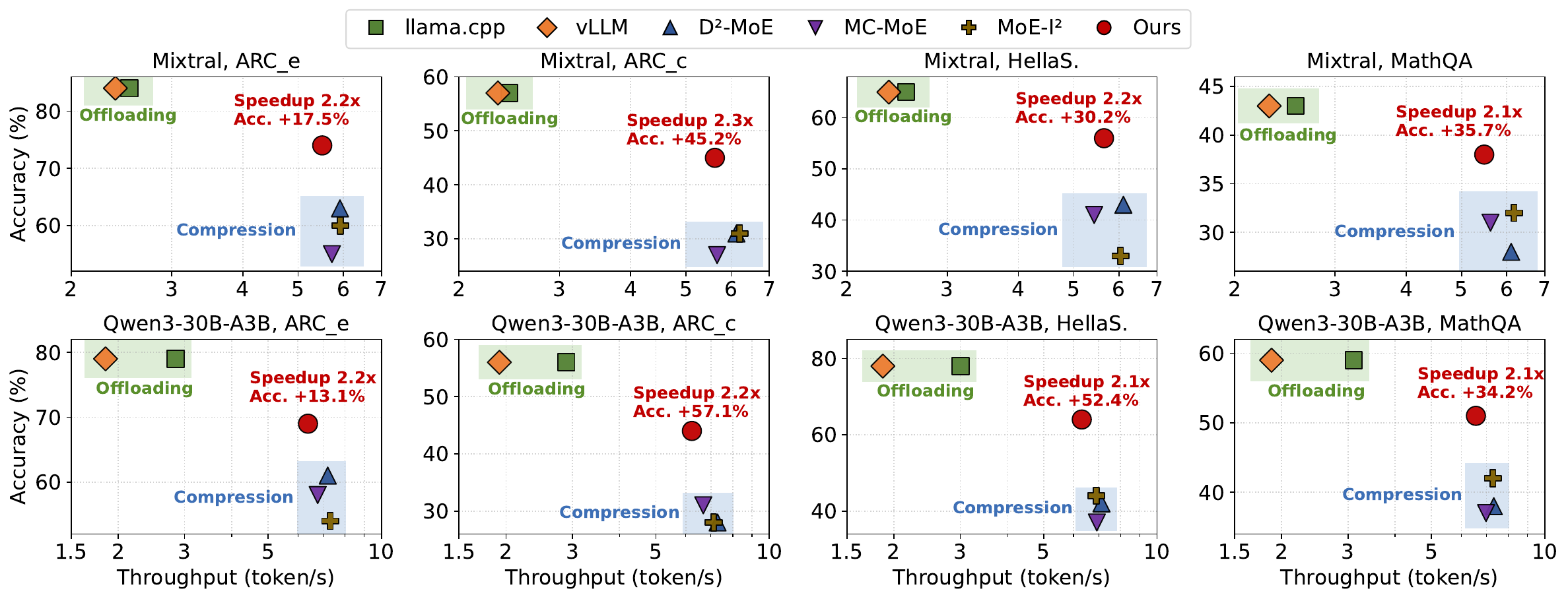}
    \vspace{-15pt}
    \caption{End-to-end throughput and accuracy comparison of \methodname across models and datasets. The green region (Offloading Methods) shows high accuracy but low efficiency, while the blue region (Compression Methods) exhibits high throughput with significant accuracy drop.}
    \label{fig:overall_performance}
\end{figure*}

%% file: body/evaluation.tex
\section{Evaluation}

\subsection{Experimental Setup}

\noindent{\textbf{Hardware.}} Experiments were conducted on NVIDIA RTX 4090 with 24GB VRAM and Intel i9-10980XE with 256GB DRAM, interconnected via PCIe Gen3x16.

\noindent{\textbf{Models.}} To showcase the versatility of \methodname, we assess its effectiveness on MoE models with varying numbers of experts, ranging from the 8-expert Mixtral 8x7B\cite{mixtral8x7b} to the 128-expert Qwen3-30B-A3B\cite{qwen3_30b_a3b}.

\noindent{\textbf{Datasets.}} We evaluate our method zero-shot across 10 datasets: three for language modeling, namely WikiText2\cite{wikitext2}, PTB\cite{PTB}, and C4\cite{C4}, and seven for commonsense reasoning, specifically OpenbookQA\cite{OpenbookQA}, WinoGrande\cite{WinoGrande}, HellaSwag\cite{HellaSwag}, PIQA\cite{PIQA}, MathQA\cite{MathQA}, ARC-e, and ARC-c\cite{ARC}.

\noindent{\textbf{Baselines.}} We compared \methodname against two categories of mainstream inference deployment solutions:
\begin{enumerate}
    \item \textbf{Full-precision Offloading:} llama.cpp (v0.3.20)\cite{llama.cpp}, vLLM (v0.20.0)\cite{vllm}, which stand as the most widely utilized inference frameworks to date. They offload partial parameters to CPU memory without compression.
    \item \textbf{GPU-only Model Compression:} D$^2$-MoE\cite{D2-MoE}, MC-MoE\cite{MC-MoE}, and MoE-I$^2$\cite{MoE-I2}, standing as the most advanced and effective compression solutions currently proposed by the academic community. During inference, these methods rely exclusively on the GPU.
\end{enumerate}

\noindent{\textbf{Implementation.}} We implemented \methodname based on the Hugging Face Transformers (v5.5.4)\cite{transformers}.

\subsection{End-to-End Performance}

\methodname demonstrates exceptional end-to-end performance, successfully achieving both high throughput and high accuracy in LLM inference. \figref{fig:overall_performance} details the extensive experimental results across mainstream models and commonsense reasoning datasets. Existing systems typically suffer from a severe performance trade-off. As indicated by the green region, offloading schemes preserve high accuracy but incur a significant throughput bottleneck. Conversely, as shown in the blue region, existing model compression methods substantially accelerate inference at the cost of severe accuracy degradation.

Our approach successfully breaks this performance barrier. Specifically, compared to traditional offloading methods, our system achieves a 2.1$\times$ to 2.3$\times$ speedup in throughput while retaining 78.9\% to 88.4\% of their accuracy. Furthermore, compared to existing compression schemes, our method yields a significant accuracy improvement of 13.1\% to 57.1\%, while maintaining 89.7\% to 93.4\% of their throughput. These results compellingly demonstrate that our design effectively overcomes the limitations of existing systems, achieving optimal performance in complex inference scenarios.

\subsection{Fine-grained Analysis}

\begin{figure*}[t]
    \centering
    \includegraphics[width=\linewidth]{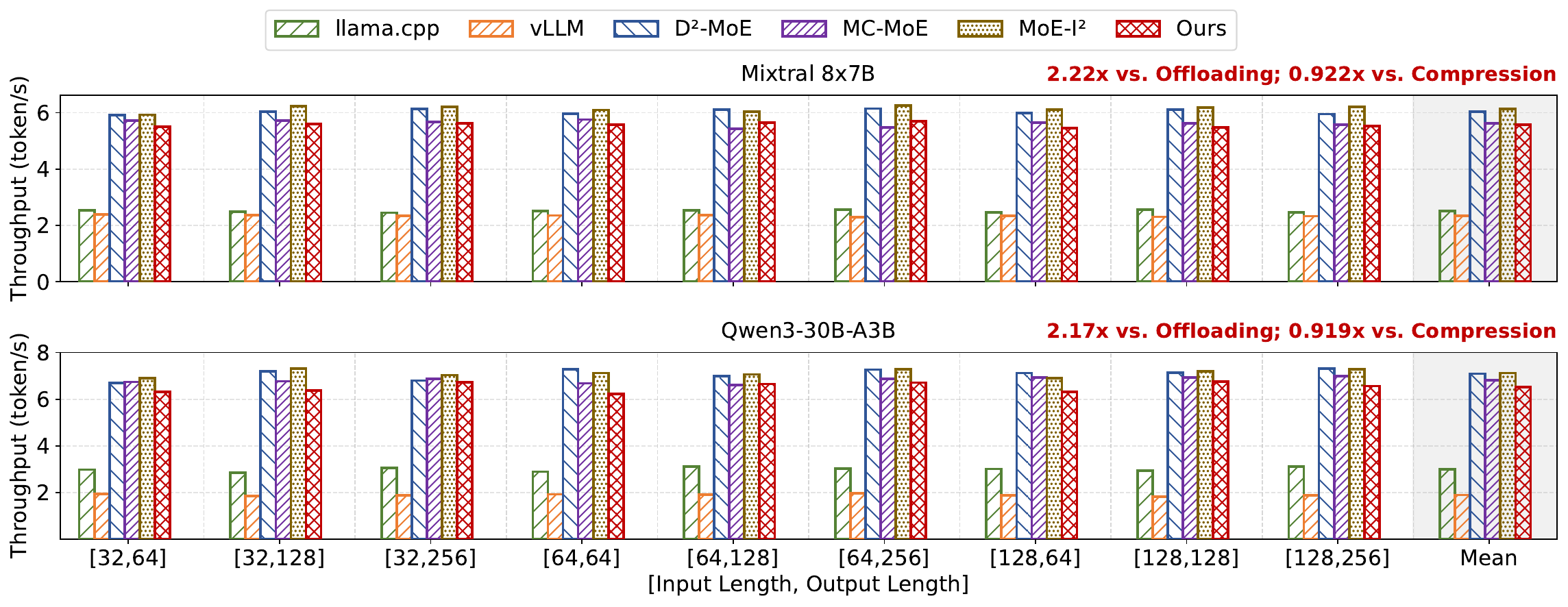}
    \vspace{-15pt}
    \caption{End-to-end performance comparison for various input and output length combinations.}
    \label{fig:throughput}
\end{figure*}

\begin{table*}[htbp]
    \centering
    \footnotesize
    \caption{Perplexity and accuracy comparison across datasets. Best results are marked in \textbf{bold}.}
    \renewcommand{\arraystretch}{1.1} 
    \begin{tabular}{c | c | c c c | c c c c c c c}
        \toprule
        Model & Method & WikiText2$\downarrow$ & PTB$\downarrow$ & C4$\downarrow$ & Openb.$\uparrow$ & ARC\_e$\uparrow$ & WinoG.$\uparrow$ & HellaS.$\uparrow$ & ARC\_c$\uparrow$ & PIQA$\uparrow$ & MathQA$\uparrow$ \\
        \midrule
        \multirow{5}{*}{Mixtral 8x7B} 
        & Full Precision & 3.98 & 12.99 & 6.78 & 0.36 & 0.84 & 0.76 & 0.65 & 0.57 & 0.82 & 0.43 \\
        \cmidrule{2-12} 
        & D$^2$-MoE  & 9.72 & 28.33 & 17.20 & 0.24 & 0.63 & \textbf{0.66} & 0.43 & 0.31 & 0.59 & 0.28 \\
        & MC-MoE   & 14.22 & 38.26 & 48.13 & 0.18 & 0.55 & 0.62 & 0.41 & 0.27 & 0.48 & 0.31 \\
        & MoE-I$^2$  & 12.08 & 31.30 & 20.22 & 0.26 & 0.60 & 0.59 & 0.33 & 0.31 & 0.54 & 0.32 \\
        \cmidrule{2-12} 
        & Ours     & \textbf{8.72} & \textbf{19.24} & \textbf{14.41} & \textbf{0.29} & \textbf{0.74} & \textbf{0.66} & \textbf{0.56} & \textbf{0.45} & \textbf{0.62} & \textbf{0.37} \\
        \midrule
        \multirow{5}{*}{Qwen3-30B-A3B} 
        & Full Precision & 8.81 & 15.40 & 12.15 & 0.44 & 0.79 & 0.71 & 0.78 & 0.56 & 0.80 & 0.59 \\
        \cmidrule{2-12} 
        & D$^2$-MoE  & 18.23 & 31.28 & 25.22 & 0.31 & 0.61 & 0.64 & 0.42 & 0.28 & 0.54 & 0.38 \\
        & MC-MoE   & 22.14 & 37.43 & 31.25 & 0.29 & 0.58 & 0.61 & 0.37 & 0.31 & 0.59 & 0.37 \\
        & MoE-I$^2$  & 18.99 & 39.83 & 34.39 & 0.29 & 0.54 & 0.61 & 0.44 & 0.28 & 0.56 & 0.42 \\
        \cmidrule{2-12} 
        & Ours     & \textbf{12.63} & \textbf{27.63} & \textbf{18.32} & \textbf{0.33} & \textbf{0.69} & \textbf{0.65} & \textbf{0.64} & \textbf{0.39} & \textbf{0.65} & \textbf{0.51} \\
        \bottomrule
    \end{tabular}
    \label{table:perplexity&accuracy}
\end{table*}

This section evaluates \methodname's throughput under diverse workloads and accuracy across NLP tasks, demonstrating its optimal efficiency-fidelity balance.

{\textbf{Throughput across different sequence lengths:}} As illustrated in the \figref{fig:throughput}, \methodname overall achieves 90\% to 95\% of the average throughput yielded by mainstream model compression algorithms, while delivering a 2.1$\times$ to 2.3$\times$ speedup over traditional offloading techniques. 

Furthermore, the advantage of our approach becomes increasingly pronounced in scenarios involving longer output lengths. This occurs because the CPU's limited parallel capacity makes prompt processing significantly less efficient than token generation; thus, longer outputs increase the proportion of the highly efficient generation phase, further amplifying our performance advantage. 

{\textbf{Perplexity and accuracy:}} \tabref{table:perplexity&accuracy} demonstrates that our method achieves optimal performance across all evaluated datasets. Both the perplexity and accuracy of our approach closely approximate those of the original full-precision models, significantly outperforming existing compression algorithms.

This superiority primarily stems from successfully overcoming the memory capacity bottleneck. Traditional algorithms are severely constrained by stringent memory budgets, such as the 24GB limit in this experiment, forcing them to excessively compress the MoE models and consequently suffer from severe accuracy degradation. Conversely, our method offloads a subset of low-rank parameters to the CPU for storage and computation. This strategy effectively circumvents the accuracy loss induced by extreme compression while preserving high model fidelity.

\subsection{Ablation Study}
\begin{figure}
    \centering
    \includegraphics[width=0.99\linewidth]{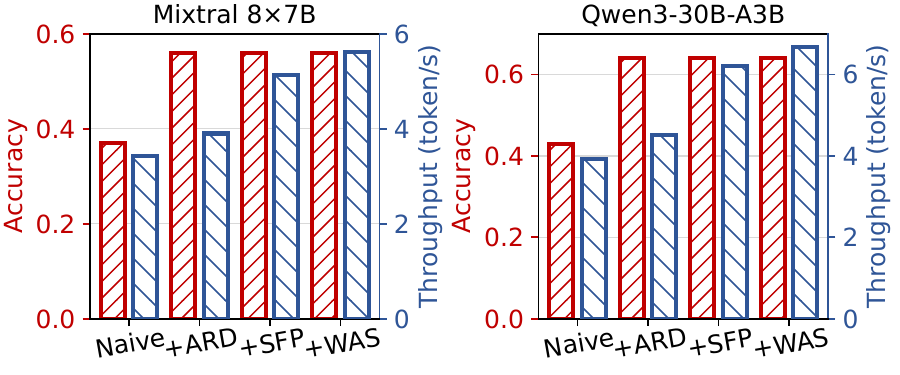}
    \vspace{-15pt}
    \caption{Ablation study of \methodname.}
    \label{fig:Ablation}
\end{figure}

As shown in \figref{fig:Ablation}, all components provide consistent and complementary benefits on Mixtral 8x7B and Qwen3-30B-A3B on the HellaSwag dataset. Compared with the naive configuration, ARD increases accuracy from 0.37 to 0.56 on Mixtral and from 0.43 to 0.64 on Qwen, corresponding to relative improvements of 51.4\% and 48.8\%, respectively. It also improves throughput by 14.0\% and 15.1\%. Adding SFP further increases throughput from 3.90 to 5.13 tokens/s on Mixtral and from 4.51 to 6.21 tokens/s on Qwen, yielding substantial gains of 31.5\% and 37.7\% without affecting accuracy. Finally, WAS provides additional throughput improvements of 9.4\% and 7.6\%. 
The complete method improves throughput by 64.0\% and 70.4\% over the naive configuration while preserving the accuracy gains introduced by ARD.

Overall, the Adaptive Rank Decomposer primarily improves model accuracy, while the Stage Fusion Pipeline delivers the largest efficiency gains and the Workload Adaptive Scheduler provides further runtime improvements; together, they achieve a superior accuracy throughput trade-off.
\subsection{Performance across Diverse Hardware}
\begin{table}[htbp]
  \centering
  \footnotesize
  \caption{Hardware Environment Configurations.}
  \label{tab:hardware_environments}
  \setlength{\tabcolsep}{3pt} 
  \begin{tabular}{@{}cccc@{}} 
    \toprule
    \textbf{Env} & \textbf{CPU (DRAM)} & \textbf{GPU (VRAM)} & \textbf{PCIe} \\
    \midrule
    {Env \#1} & Intel i9-10980XE (256 GB) & RTX 4090 (24 GB) & Gen 3.0 \\
    {Env \#2} & Intel Platinum 8358P (32 GB) & A100 (40 GB) & Gen 4.0 \\
    {Env \#3} & Intel Silver 4214 (256 GB) & Tesla T4 (16 GB) & Gen 3.0 \\
    {Env \#4} & Intel i5-13600KF (32 GB) & RTX 4060Ti (16 GB) & Gen 4.0 \\
    \bottomrule
  \end{tabular}
\end{table}

\vspace{10pt}

\begin{table}[htbp]
    \centering
    \footnotesize
    \caption{Accuracy retention and speedup across different hardware environments.}
    \renewcommand{\arraystretch}{1.0} 
    \begin{tabular}{c | c | c c}
        \toprule
        \textbf{Env} & \textbf{Model} & \textbf{Accuracy Retention} & \textbf{Speedup} \\
        \midrule
        \multirow{2}{*}{Env \#1} 
        & Mixtral 8x7B & 86.2\% & 2.23$\times$ \\
        \cmidrule{2-4} 
        & Qwen3-30B-A3B & 88.7\% & 2.13$\times$ \\
        \midrule
        \multirow{2}{*}{Env \#2} 
        & Mixtral 8x7B & 84.4\% & 1.72$\times$ \\
        \cmidrule{2-4} 
        & Qwen3-30B-A3B & 83.8\% & 1.49$\times$ \\
        \midrule
        \multirow{2}{*}{Env \#3} 
        & Mixtral 8x7B & 85.2\% & 3.41$\times$ \\
        \cmidrule{2-4} 
        & Qwen3-30B-A3B & 85.9\% & 3.53$\times$ \\
        \midrule
        \multirow{2}{*}{Env \#4} 
        & Mixtral 8x7B & 72.2\% & 2.57$\times$ \\
        \cmidrule{2-4} 
        & Qwen3-30B-A3B & 69.3\% & 2.76$\times$ \\
        \bottomrule
    \end{tabular}
    \label{table:hardware_results}
\end{table}

\tabref{tab:hardware_environments} summarizes four hardware configurations: balanced CPU/GPU memory (Env \#1), GPU-rich but CPU-limited (Env \#2), CPU-rich but GPU-limited (Env \#3), and strictly constrained in both (Env \#4).

As shown in \tabref{table:hardware_results}, \methodname consistently achieves favorable accuracy retention and speedup (vs llama.cpp)  across all environments on HellaSwag dataset. Env \#2 and Env \#3 benefit from larger GPU memory and CPU memory, respectively, allowing more Base–Delta information to be preserved and therefore maintaining relatively high accuracy. 

Env \#3 yields the highest speedups (up to 3.53$\times$) because its legacy Tesla T4 GPU and PCIe 3.0 bandwidth severely bottleneck traditional offloading. \methodname overcomes this by executing rank-space projections natively on the abundant CPU memory. This reduces cross-device traffic to negligible low-rank codes, effectively eliminating the PCIe bottleneck and maximizing heterogeneous compute efficiency.

In Env \#4, the simultaneous memory constraints require more aggressive compression, resulting in lower accuracy retention; nevertheless,  \methodname still delivers speedups of 2.57×–2.76×, demonstrating robust adaptability across diverse hardware configurations.

\subsection{Accuracy under Varying GPU Memory Budgets}
\begin{figure}
    \centering
    \includegraphics[width=0.99\linewidth]{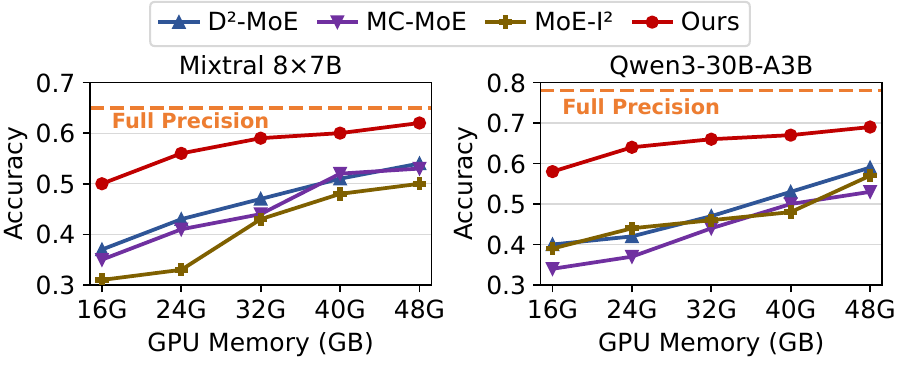}
    \vspace{-15pt}
    \caption{Accuracy under Varying GPU Memory Budgets.}
    \label{fig:VRAM}
\end{figure}

We evaluate model accuracy under varying GPU memory budgets on Env \#1. The available GPU memory budget is varied from 16 GB to 48 GB, and all methods are evaluated under the same constraint. The orange dashed lines denote full-precision accuracy.

As shown in \figref{fig:VRAM}, accuracy generally improves with increasing GPU memory. \methodname consistently achieves the best results on both models, with larger gains under tighter budgets. At 16 GB, it reaches approximately 0.50 and 0.58 accuracy on Mixtral 8×7B and Qwen3-30B-A3B, respectively. At 48 GB, the corresponding values increase to about 0.62 and 0.69, approaching full-precision performance. These results show that \methodname preserves model capability more effectively across different GPU memory constraints.

\subsection{Batch Size \& Sequence Length Scalability}

\begin{figure}
    \centering
    \includegraphics[width=0.99\linewidth]{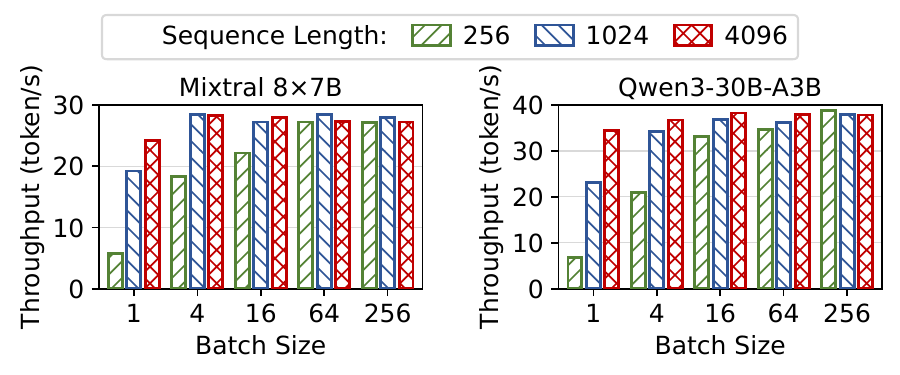}
    \vspace{-15pt}
    \caption{Batch Size \& Sequence Length Scalability.}
    \label{fig:batch}
\end{figure}

As shown in \figref{fig:batch}, throughput increases with batch size on both models, with the largest gains from batch sizes 1 to 16, and gradually saturates thereafter. Longer sequences achieve higher throughput at small batches by improving utilization and amortizing routing and scheduling overhead. As batch size grows, the gap across sequence lengths narrows, while long sequences occasionally show slight degradation due to additional attention and memory-access costs. 

Overall, \methodname scales effectively across different batch sizes and sequence lengths while maintaining stable throughput under larger workloads.

%% file: body/conclusion.tex
\section{Conclusion}

This paper presents \methodname, a heterogeneous MoE inference framework for resource-constrained devices. We find that Base--Delta decomposition naturally matches CPU--GPU characteristics: shared Bases are well suited to GPUs, while compact and sparsely activated Deltas are better suited to CPUs. This design avoids aggressive compression and full-expert offloading, achieving a better accuracy--throughput trade-off. Experiments across multiple hardware platforms confirm its effectiveness and generality.

%% file: reference.bib
@article{mixtral8x7b,
  title={Mixtral of experts},
  author={Jiang, Albert Q and Sablayrolles, Alexandre and Roux, Antoine and Mensch, Arthur and Savary, Blanche and Bamford, Chris and Chaplot, Devendra Singh and Casas, Diego de las and Hanna, Emma Bou and Bressand, Florian and others},
  journal={arXiv preprint arXiv:2401.04088},
  year={2024}
}

@misc{qwen3_30b_a3b,
  author       = {Qwen Team},
  title        = {Qwen3-30B-A3B},
  year         = {2026},
  publisher    = {Hugging Face},
  journal      = {Hugging Face Repository},
  howpublished = {\url{https://huggingface.co/Qwen/Qwen3-30B-A3B}}
}

@inproceedings{wikitext2,
  title={Pointer Sentinel Mixture Models},
  author={Merity, Stephen and Xiong, Caiming and Bradbury, James and Socher, Richard},
  booktitle={International Conference on Learning Representations (ICLR)},
  year={2017}
}

@article{PTB,
  title={Building a large annotated corpus of English: The Penn Treebank},
  author={Marcus, Mitchell and Santorini, Beatrice and Marcinkiewicz, Mary Ann},
  journal={Computational linguistics},
  volume={19},
  number={2},
  pages={313--330},
  year={1993}
}

@article{C4,
  title={Exploring the limits of transfer learning with a unified text-to-text transformer},
  author={Raffel, Colin and Shazeer, Noam and Roberts, Adam and Lee, Katherine and Narang, Sharan and Matena, Michael and Zhou, Yanqi and Li, Wei and Liu, Peter J},
  journal={Journal of Machine Learning Research},
  volume={21},
  number={140},
  pages={1--67},
  year={2020}
}

@inproceedings{OpenbookQA,
  title={Can a suit of armor conduct electricity? a new dataset for open book question answering},
  author={Mihaylov, Todor and Clark, Peter and Khot, Tushar and Sabharwal, Ashish},
  booktitle={Proceedings of the 2018 Conference on Empirical Methods in Natural Language Processing (EMNLP)},
  pages={2381--2391},
  year={2018}
}

@inproceedings{WinoGrande,
  title={WinoGrande: An Adversarial Winograd Schema Challenge at Scale},
  author={Sakaguchi, Keisuke and Bras, Ronan Le and Bhagavatula, Chandra and Choi, Yejin},
  booktitle={Proceedings of the AAAI Conference on Artificial Intelligence},
  volume={34},
  number={05},
  pages={8732--8740},
  year={2020}
}

@inproceedings{HellaSwag,
  title={HellaSwag: Can a machine really finish your sentence?},
  author={Zellers, Rowan and Holtzman, Ari and Bisk, Yonatan and Farhadi, Ali and Choi, Yejin},
  booktitle={Proceedings of the 57th Annual Meeting of the Association for Computational Linguistics (ACL)},
  pages={3472--3482},
  year={2019}
}

@inproceedings{PIQA,
  title={PIQA: Reasoning about physical commonsense in natural language},
  author={Bisk, Yonatan and Zellers, Rowan and Gao, Jianfeng and Choi, Yejin},
  booktitle={Proceedings of the AAAI Conference on Artificial Intelligence},
  volume={34},
  number={05},
  pages={7432--7439},
  year={2020}
}

@inproceedings{MathQA,
  title={MathQA: Towards Interpretable Math Word Problem Solving with Operation-Based Formalisms},
  author={Amini, Aida and Gabriel, Saadia and Lin, Shanchuan and Koncel-Kedziorski, Rik and Choi, Yejin and Hajishirzi, Hannaneh},
  booktitle={Proceedings of the 2019 Conference of the North American Chapter of the Association for Computational Linguistics: Human Language Technologies (NAACL-HLT)},
  pages={2357--2367},
  year={2019}
}

@article{ARC,
  title={Think you have solved question answering? try arc, the ai2 reasoning challenge},
  author={Clark, Peter and Cowhey, Isaac and Etzioni, Oren and Khot, Tushar and Sabharwal, Ashish and Schoenick, Carissa and Tafjord, Oyvind},
  journal={arXiv preprint arXiv:1803.05457},
  year={2018}
}

@misc{llama.cpp,
  author = {Gerganov, Georgi},
  title = {llama.cpp: Port of Facebook's LLaMA model in C/C++},
  year = {2023},
  publisher = {GitHub},
  journal = {GitHub repository},
  howpublished = {\url{https://github.com/ggerganov/llama.cpp}}
}

@inproceedings{vllm,
  title={Efficient Memory Management for Large Language Model Serving with PagedAttention},
  author={Kwon, Woosuk and Li, Zhuohan and Zhuang, Siyuan and Sheng, Ying and Zheng, Lianmin and Yu, Cody Hao and Gonzalez, Joseph E and Zhang, Hao and Stoica, Ion},
  booktitle={Proceedings of the 29th Symposium on Operating Systems Principles (SOSP)},
  pages={611--626},
  year={2023}
}

@inproceedings{D2-MoE,
	title = {Delta Decompression for {MoE}-based {LLMs} Compression},
	eventtitle = {Forty-second International Conference on Machine Learning},
	author = {Gu, Hao and Li, Wei and Li, Lujun and Qiyuan, Zhu and Lee, Mark G. and Sun, Shengjie and Xue, Wei and Guo, Yike},
	urldate = {2026-03-31},
	date = {2025-06-18},
	langid = {english}
}

@inproceedings{
    MC-MoE,
    title={Mixture Compressor for Mixture-of-Experts {LLM}s Gains More},
    author={Wei Huang and Yue Liao and Jianhui Liu and Ruifei He and Haoru Tan and Shiming Zhang and Hongsheng Li and Si Liu and XIAOJUAN QI},
    booktitle={The Thirteenth International Conference on Learning Representations},
    year={2025},
}

@inproceedings{MoE-I2,
    title = "{M}o{E}-I$^2$: Compressing Mixture of Experts Models through Inter-Expert Pruning and Intra-Expert Low-Rank Decomposition",
    author = "Yang, Cheng  and
      Sui, Yang  and
      Xiao, Jinqi  and
      Huang, Lingyi  and
      Gong, Yu  and
      Duan, Yuanlin  and
      Jia, Wenqi  and
      Yin, Miao  and
      Cheng, Yu  and
      Yuan, Bo",
    booktitle = "Findings of the Association for Computational Linguistics: EMNLP 2024",
    month = nov,
    year = "2024"
}

@inproceedings{transformers,
    title = "Transformers: State-of-the-Art Natural Language Processing",
    author = "Wolf, Thomas  and
      Debut, Lysandre  and
      Sanh, Victor  and
      Chaumond, Julien  and
      Delangue, Clement  and
      Moi, Anthony  and
      Cistac, Pierric  and
      Rault, Tim  and
      Louf, R{\'e}mi  and
      Funtowicz, Morgan  and
      Davison, Joe  and
      Shleifer, Sam  and
      von Platen, Patrick  and
      Ma, Clara  and
      Jernite, Yacine  and
      Plu, Julien  and
      Xu, Canwen  and
      Le Scao, Teven  and
      Gugger, Sylvain  and
      Drame, Mariama  and
      Lhoest, Quentin  and
      Rush, Alexander M.",
    booktitle = "Proceedings of the 2020 Conference on Empirical Methods in Natural Language Processing: System Demonstrations",
    year = "2020",
    address = "Online"
}

@inproceedings {Mooncake,
author = {Ruoyu Qin and Zheming Li and Weiran He and Jialei Cui and Feng Ren and Mingxing Zhang and Yongwei Wu and Weimin Zheng and Xinran Xu},
title = {Mooncake: Trading More Storage for Less Computation {\textemdash} A {KVCache-centric} Architecture for Serving {LLM} Chatbot},
booktitle = {23rd USENIX Conference on File and Storage Technologies (FAST 25)},
year = {2025},
}

@inproceedings{splitwise,
  title={Splitwise: Efficient Generative LLM Inference Using Phase Splitting},
  author={Patel, Pratyush and Choukse, Esha and Zhang, Chaojie and Qiao, Aashaka and Saeed, Aamer and Min, Jun and Wu, Lisa and Haj-Ali, Ameer},
  booktitle={ACM/IEEE 51st Annual International Symposium on Computer Architecture (ISCA)},
  pages={332--347},
  year={2024},
  organization={IEEE}
}

@inproceedings{distserve,
  title={DistServe: Disaggregating Prefill and Decoding for Goodput-optimized Large Language Model Serving},
  author={Zhong, Yinmin and Liu, Shengyu and Chen, Junda and Zhao, Jianjian and Zhu, Yibo and Liu, Xuanzhe and Jin, Xin and Peng, Hao},
  booktitle={18th USENIX Symposium on Operating Systems Design and Implementation (OSDI 24)},
  pages={717--733},
  year={2024},
  publisher={USENIX Association}
}

@inproceedings{resmoe,
author = {Ai, Mengting and Wei, Tianxin and Chen, Yifan and Zeng, Zhichen and Zhao, Ritchie and Varatkar, Girish and Rouhani, Bita Darvish and Tang, Xianfeng and Tong, Hanghang and He, Jingrui},
title = {ResMoE: Space-efficient Compression of Mixture of Experts LLMs via Residual Restoration},
series = {KDD '25}
}

@inproceedings{
reap,
title={{REAP} the Experts: Why Pruning Prevails for One-Shot MoE compression},
author={Mike Lasby and Ivan Lazarevich and Nish Sinnadurai and Sean Lie and Yani Ioannou and Vithursan Thangarasa},
booktitle={The Fourteenth International Conference on Learning Representations},
year={2026},
url={https://openreview.net/forum?id=ukGxWd2aDG}
}

@inproceedings{
diep,
title={Di{EP}: Adaptive Mixture-of-Experts Compression through Differentiable Expert Pruning},
author={Sikai Bai and Haoxi Li and Jie ZHANG and Zicong Hong and Song Guo},
booktitle={The Thirty-ninth Annual Conference on Neural Information Processing Systems},
year={2025},
}

@inproceedings{NAEE,
    title = "Not All Experts are Equal: Efficient Expert Pruning and Skipping for Mixture-of-Experts Large Language Models",
    author = "Lu, Xudong  and
      Liu, Qi  and
      Xu, Yuhui  and
      Zhou, Aojun  and
      Huang, Siyuan  and
      Zhang, Bo  and
      Yan, Junchi  and
      Li, Hongsheng",
    editor = "Ku, Lun-Wei  and
      Martins, Andre  and
      Srikumar, Vivek",
    booktitle = "Proceedings of the 62nd Annual Meeting of the Association for Computational Linguistics (Volume 1: Long Papers)",
    month = aug,
    year = "2024",
}

@misc{mobe,
      title={MoBE: Mixture-of-Basis-Experts for Compressing MoE-based LLMs}, 
      author={Xiaodong Chen and Mingming Ha and Zhenzhong Lan and Jing Zhang and Jianguo Li},
      year={2025},
      eprint={2508.05257},
      archivePrefix={arXiv},
      primaryClass={cs.LG},
      url={https://arxiv.org/abs/2508.05257}, 
}

@misc{puzzlemoe,
      title={PuzzleMoE: Efficient Compression of Large Mixture-of-Experts Models via Sparse Expert Merging and Bit-packed inference}, 
      author={Yushu Zhao and Zheng Wang and Minjia Zhang},
      year={2026},
      eprint={2511.04805},
      archivePrefix={arXiv},
      primaryClass={cs.LG},
      url={https://arxiv.org/abs/2511.04805}, 
}

@article{sub-moe,
	title = {Sub-{MoE}: Efficient Mixture-of-Expert {LLMs} Compression via Subspace Expert Merging},
	journaltitle = {Proceedings of the {AAAI} Conference on Artificial Intelligence},
	author = {Li, Lujun and Zhu, Qiyuan and Wang, Jiacheng and Qin, Xiaoyu and Li, Wei and Gu, Hao and Han, Sirui and Guo, Yike},
}

@InProceedings{retrain-moe,
  title = 	 {Retraining-free Merging of Sparse {M}o{E} via Hierarchical Clustering},
  author =       {Chen, I-Chun and Liu, Hsu-Shen and Sun, Wei-Fang and Chao, Chen-Hao and Hsu, Yen-Chang and Lee, Chun-Yi},
  booktitle = 	 {Proceedings of the 42nd International Conference on Machine Learning},
}

@inproceedings{fiddler,
  author       = {Keisuke Kamahori and Yile Gu and Kan Zhu and Baris Kasikci},
  title        = {Fiddler: CPU-GPU Orchestration for Fast Inference of Mixture-of-Experts Models},
  booktitle    = {Proceedings of the International Conference on Learning Representations, ICLR'2025},
}

@inproceedings{powerinfer,
author = {Song, Yixin and Mi, Zeyu and Xie, Haotong and Chen, Haibo},
title = {PowerInfer: Fast Large Language Model Serving with a Consumer-grade GPU},

isbn = {9798400712517},

doi = {10.1145/3694715.3695964},
booktitle = {Proceedings of Symposium on Operating Systems Principles, SOSP'2024},
location = {Austin, TX, USA},

}

@article{moe-infinity,
  title={Moe-infinity: Activation-aware expert offloading for efficient moe serving},
  author={Xue, Leyang and Fu, Yao and Lu, Zhan and Mai, Luo and Marina, Mahesh},
  journal={arXiv e-prints arXiv:2401.14361},
  year={2025},
}

@article{fastdecode,
      title={FastDecode: High-Throughput GPU-Efficient LLM Serving using Heterogeneous Pipelines}, 
      author={Jiaao He and Jidong Zhai},
      year={2024},
      journal={arXiv e-prints arXiv:2403.11421},
      archivePrefix={arXiv},
      primaryClass={cs.DC},
      url={https://arxiv.org/abs/2403.11421}, 
}

@inproceedings{Klotski,
author = {Fang, Zhiyuan and Huang, Yuegui and Hong, Zicong and Lyu, Yufeng and Chen, Wuhui and others},
title = {Klotski: Efficient Mixture-of-Expert Inference via Expert-Aware Multi-Batch Pipeline},
isbn = {9798400710797},
doi = {10.1145/3676641.3716261},
booktitle = {Proceedings of  ACM International Conference on Architectural Support for Programming Languages and Operating Systems, ASPLOS'2025},
}

@inproceedings{hetegen,
	title = {{HeteGen}: {Efficient} {Heterogeneous} {Parallel} {Inference} for {Large} {Language} {Models} on {Resource}-{Constrained} {Devices}},
	shorttitle = {{HeteGen}},
	booktitle = {Proceedings of {Machine} {Learning} and {Systems}, MLSys'2024},
	author = {Xuanlei, Zhao and Jia, Bin and Zhou, Haotian and Liu, Ziming and Cheng, Shenggan and You, Yang},

}

@article{fastinference_offloading,
      title={Fast Inference of Mixture-of-Experts Language Models with Offloading}, 
      author={Artyom Eliseev and Denis Mazur},
      year={2023},
      journal={arXiv preprint arXiv:2312.17238},
}

@misc{CKA,
      title={Similarity of Neural Network Representations Revisited}, 
      author={Simon Kornblith and Mohammad Norouzi and Honglak Lee and Geoffrey Hinton},
      year={2019},
      eprint={1905.00414},
      archivePrefix={arXiv},
      primaryClass={cs.LG},
      url={https://arxiv.org/abs/1905.00414}, 
}

@misc{kimik3,
      title={Kimi K3: Open Frontier Intelligence}, 
      author={Kimi Team and Tongtong Bai and Yifan Bai and Yiping Bao and M. C. and others},
      year={2026},
      eprint={2607.24653},
      archivePrefix={arXiv},
      primaryClass={cs.CL},
      url={https://arxiv.org/abs/2607.24653}, 
}

@misc{deepSeekv4,
      title={DeepSeek-V4: Towards Highly Efficient Million-Token Context Intelligence}, 
      author={DeepSeek-AI and Anyi Xu and Bangcai Lin and Bing Xue and Bingxuan Wang and others},
      year={2026},
      eprint={2606.19348},
      archivePrefix={arXiv},
      primaryClass={cs.CL},
      url={https://arxiv.org/abs/2606.19348}, 
}
